\documentclass[aps,prl,reprint,superscriptaddress,amsmath,amssymb,floatfix]{revtex4-2}
\usepackage[T1]{fontenc}
\usepackage{graphicx}
\usepackage{bm}
\usepackage{xcolor}
\usepackage{booktabs}
\usepackage{longtable}
\usepackage[hidelinks]{hyperref}
\newcommand{\FRB}{\mathcal F_{\mathrm{RB}}}
\newcommand{\Ec}{\mathbb E_c}
\newcommand{\RePart}{\operatorname{Re}}

\begin{document}

\title{Gate Compilation as a Circuit-Level Spectral Filter for Detuning Noise in a Silicon Spin Qubit}

\author{Yi-Chao Liu}
\affiliation{Laboratory of Quantum Information, University of Science and Technology of China, Hefei, Anhui 230026, China}
\affiliation{CAS Center for Excellence in Quantum Information and Quantum Physics, University of Science and Technology of China, Hefei, Anhui 230026, China}
\affiliation{Hefei National Laboratory, Hefei, Anhui 230088, China}

\author{Wen-Long Lu}
\affiliation{Laboratory of Quantum Information, University of Science and Technology of China, Hefei, Anhui 230026, China}
\affiliation{CAS Center for Excellence in Quantum Information and Quantum Physics, University of Science and Technology of China, Hefei, Anhui 230026, China}
\affiliation{Hefei National Laboratory, Hefei, Anhui 230088, China}

\author{Run-Ze Zhang}
\affiliation{Laboratory of Quantum Information, University of Science and Technology of China, Hefei, Anhui 230026, China}
\affiliation{CAS Center for Excellence in Quantum Information and Quantum Physics, University of Science and Technology of China, Hefei, Anhui 230026, China}
\affiliation{Hefei National Laboratory, Hefei, Anhui 230088, China}

\author{Jia-Min Kang}
\affiliation{Laboratory of Quantum Information, University of Science and Technology of China, Hefei, Anhui 230026, China}
\affiliation{CAS Center for Excellence in Quantum Information and Quantum Physics, University of Science and Technology of China, Hefei, Anhui 230026, China}
\affiliation{Hefei National Laboratory, Hefei, Anhui 230088, China}

\author{You-Jia Wang}
\affiliation{Laboratory of Quantum Information, University of Science and Technology of China, Hefei, Anhui 230026, China}
\affiliation{CAS Center for Excellence in Quantum Information and Quantum Physics, University of Science and Technology of China, Hefei, Anhui 230026, China}
\affiliation{Hefei National Laboratory, Hefei, Anhui 230088, China}

\author{Di Liu}
\affiliation{Hefei National Laboratory, Hefei, Anhui 230088, China}

\author{Wen-Long Ma}
\affiliation{State Key Laboratory of Semiconductor Physics and Chip Technologies, Institute of Semiconductors, Chinese Academy of Sciences, Beijing 100083, China}
\affiliation{Center of Materials Science and Opto-Electronic Technology, University of Chinese Academy of Sciences, Beijing 100049, China}

\author{Gang Cao}
\affiliation{Laboratory of Quantum Information, University of Science and Technology of China, Hefei, Anhui 230026, China}
\affiliation{CAS Center for Excellence in Quantum Information and Quantum Physics, University of Science and Technology of China, Hefei, Anhui 230026, China}
\affiliation{Hefei National Laboratory, Hefei, Anhui 230088, China}

\author{Hai-Ou Li}
\affiliation{Laboratory of Quantum Information, University of Science and Technology of China, Hefei, Anhui 230026, China}
\affiliation{CAS Center for Excellence in Quantum Information and Quantum Physics, University of Science and Technology of China, Hefei, Anhui 230026, China}
\affiliation{Hefei National Laboratory, Hefei, Anhui 230088, China}

\author{Bao-Chuan Wang} \email{bchwang@hfnl.cn} 
\affiliation{Hefei National Laboratory, Hefei, Anhui 230088, China}

\author{Guo-Ping Guo} \email{gpguo@ustc.edu.cn} 
\affiliation{Laboratory of Quantum Information, University of Science and Technology of China, Hefei, Anhui 230026, China}
\affiliation{CAS Center for Excellence in Quantum Information and Quantum Physics, University of Science and Technology of China, Hefei, Anhui 230026, China}
\affiliation{Hefei National Laboratory, Hefei, Anhui 230088, China}
\affiliation{Origin Quantum Computing Company Limited, Hefei, Anhui 230088, China}

\date{\today}

\begin{abstract}
Slow qubit-frequency fluctuations are a major limitation on gate fidelity in solid-state qubits. Dynamical decoupling and pulse shaping are widely used to suppress detuning errors, whereas native-gate compilation in quantum circuits is usually treated as a neutral translation layer. Here, we show theoretically and experimentally that compilation itself acts as a circuit-level spectral filter that can suppress, transmit, or even amplify low-frequency detuning errors. To quantify this filtering independently of any specific circuit, we average over random Clifford sequences, deriving a closed-form filter function for unequal-duration compilations and a criterion that determines which compilations suppress first-order low-frequency errors. Direct frequency-resolved measurements on five Clifford compilations built from the same calibrated $\pi/2$ pulse in a Si/SiGe single-spin qubit agree quantitatively with parameter-free predictions. Moreover, since standard and interleaved randomized benchmarking rely on the same underlying random Clifford sequences, this filtering produces large compilation-dependent differences in their measured error rates. Native-gate compilation thus provides a quantitatively predictable circuit-level filter that can be matched to a qubit's noise spectrum and is essential for interpreting single-qubit benchmarks.
\end{abstract}

\maketitle

\textit{Introduction.}---In solid-state qubits, such as semiconductor spin qubits~\cite{Fogarty2015,Yoneda2018,Struck2020,RojasArias2025} and superconducting flux qubits~\cite{Bylander2011}, qubit coherence and gate performance are often limited by slow qubit-frequency fluctuations that persist across successive operations, leading to temporally correlated gate errors. Coherent suppression of these errors typically relies on dynamical decoupling---such as Hahn echo and Carr--Purcell--Meiboom--Gill (CPMG) sequences---during idle intervals~\cite{Cywinski2008,Bylander2011}, or on dynamically corrected gates and pulse shaping during gate operations~\cite{Khodjasteh2009,Edmunds2020}. Since these techniques generally require extra pulses, longer gate durations, or shaped waveforms, circuit-level alternatives have been explored, including hidden-inverse decompositions~\cite{Zhang2022}, symmetric virtual-$Z$ compilations~\cite{Vezvaee2025}, and deterministic twirling~\cite{Zeng2026}. However, it remains unclear how native-gate compilation with a fixed pulse determines a circuit's sensitivity to detuning noise across frequencies. Filter functions quantify such frequency-resolved sensitivity, but previous work has primarily focused on individual gates, shaped pulses, or specific fixed circuits~\cite{Green2013,Cerfontaine2021,Soare2014,Frey2017}.

Randomized benchmarking (RB)~\cite{Emerson2005,Knill2008,Magesan2011,Magesan2012PRA,Yoneda2018,Wu2026,Takeda2026} and interleaved RB (IRB)~\cite{Magesan2012IRB} are the standard protocols for quantifying average and individual gate fidelities, using random Clifford sequences rather than a single fixed circuit. Under temporally correlated noise, however, these benchmarks no longer isolate independent gate errors, but instead reflect circuit-level error accumulation~\cite{Fogarty2015,Ball2016,Fong2017,FigueroaRomero2021,Brillant2025,Pushp2026}. Although correlated-noise effects in RB~\cite{Ball2016,Mavadia2018,Edmunds2020,Hangleiter2021,Brillant2025,Kowsari2026APS} and gate-dependent or compilation effects in Markovian RB~\cite{Proctor2017,Wallman2018,CarignanDugas2018,Boone2019,Polloreno2026} have been studied, a closed-form filter-function framework for unequal-duration native-gate compilations and direct frequency-resolved measurements linking compilation-dependent filtering to standard and interleaved RB have not yet been established.

Here, we characterize native-gate compilation independently of any specific circuit by evaluating its spectral response over the random Clifford sequences of standard RB. We derive a closed-form RB filter function $\FRB(f)$ for unequal-duration compilations, together with a criterion that determines which compilations suppress first-order low-frequency detuning errors. We test these predictions on five different Clifford compilations built from the same calibrated $\pi/2$ pulse in a Si/SiGe single-spin qubit. By injecting single-frequency detuning noise into RB sequences, we measure $\FRB(f)$ directly across frequencies and demonstrate how this spectral filtering governs standard and interleaved RB error rates.

\begin{figure}[t]
\includegraphics{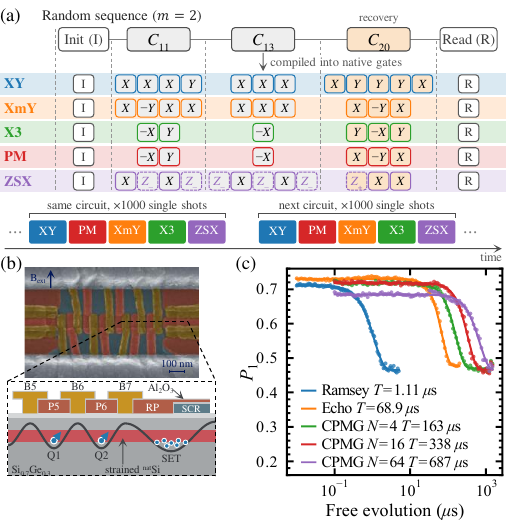}
\caption{(a) Compilation and measurement protocol for one random sequence of length $m=2$ ($C_{11}C_{13}$ and recovery gate $C_{20}$; indexed in Table~S1 of the Supplemental Material), compiled five ways; dashed boxes denote zero-duration virtual-$Z$ gates. Each circuit is bracketed by initialization (I) and readout (R), and the five compiled circuits are executed sequentially within one waveform. (b) False-colored scanning electron micrograph of a nominally identical device and schematic cross section along the dashed line; the arrow marks the external magnetic field $B_{\rm ext}$, and SET denotes the single-electron transistor used for charge sensing. (c) Probability $P_1$ of measuring state $|1\rangle$ versus total free-evolution time for Ramsey, Hahn-echo, and CPMG ($N$ refocusing pulses) decays, fitted to $A\exp[-(t/T)^\beta]+B$ with fitted $T$ in the legend (acquisition times in Sec.~S1~B of the Supplemental Material).}
\label{fig:1}
\end{figure}

\textit{RB filter function of native-gate compilations.}---To quantify how native-gate compilation filters detuning noise and determines RB error rates, we consider standard RB circuits consisting of $m$ random Clifford gates followed by a recovery gate, with the entire circuit compiled into native pulses [Fig.~\ref{fig:1}(a)]; the resulting survival-probability decay yields an error per Clifford $r$ that is insensitive to state preparation and measurement (SPAM) errors~\cite{Magesan2011,Magesan2012PRA}. Following the filter-function formalism in Secs.~S2~A--S2~C of the Supplemental Material~\cite{SM}, we work in the rotating frame ($\hbar=1$), where a qubit driven with Rabi-frequency envelope $f_R(t)$ and piecewise-constant phase $\phi(t)$, subject to a weak frequency detuning $\delta(t)$, is governed by the Hamiltonian
\begin{equation}
\begin{aligned}
H(t)&=H_0(t)+H_\delta(t)\\
    &=\pi f_R(t)\,[\cos\phi(t)\,\sigma_x+\sin\phi(t)\,\sigma_y]+\pi\delta(t)\,\sigma_z,
\end{aligned}
\label{eq:H}
\end{equation}
with Pauli matrices $\bm{\sigma}=(\sigma_x,\sigma_y,\sigma_z)$. For each compiled Clifford gate $c$ of duration $T_c$, its ideal propagator $U_c(t)$ is given by $\mathcal T\exp[-i\int_0^t H_0(t')\,dt']$ during physical pulses together with any instantaneous virtual-$Z$ frame updates; transforming into the interaction picture gives $U_c^\dagger(t)\sigma_z U_c(t)=\bm{n}_c(t)\cdot\bm{\sigma}$, where the unit row vector $\bm{n}_c(t)$ tracks the instantaneous orientation of the rotated $\sigma_z$-error axis. To first order in $\delta(t)$, the detuning response of gate $c$ is $\bm{Y}_c(f)=\int_0^{T_c}\bm{n}_c(t)e^{-i2\pi ft}\,dt$~\cite{Green2013}, and its ideal Clifford operation corresponds to the rotation matrix $G_c$ defined by $U_c^\dagger(\bm{v}\cdot\bm{\sigma})U_c=(\bm{v}G_c)\cdot\bm{\sigma}$.

For a concatenated $m$-Clifford sequence $(c_1,\dots,c_m)$ with Clifford start times $t_k$, each gate's detuning response is rotated by the preceding ideal gates, yielding $\bm{Y}_{\rm seq}(f)=\sum_{k=1}^m e^{-i2\pi ft_k}\bm{Y}_{c_k}(f)P_{k-1}$, where $P_{k-1}=G_{c_{k-1}}\cdots G_{c_1}$ ($P_0=I$) is the cumulative rotation matrix~\cite{Cerfontaine2021,Hangleiter2021}. For weak, stationary detuning noise with two-sided power spectral density $S(f)$, defined by $\mathbb E_\delta[\delta(t+u)\delta(t)]=\int_{-\infty}^{\infty}S(f)\,e^{i2\pi fu}\,df$, a single sequence has leading-order infidelity $\frac{(2\pi)^2}{6}\int_{-\infty}^{\infty}S(f)\,|\bm{Y}_{\rm seq}(f)|^2\,df$~\cite{Green2013,Cerfontaine2021,Hangleiter2021}. Averaging this infidelity uniformly over all $24^m$ Clifford sequences via $\mathbb E_{\rm seq}[\cdot]$ and dividing by $m$ in the limit $m\to\infty$ then yields the detuning-noise contribution to the error per Clifford $r$,
\begin{equation}
r=\frac{(2\pi)^2}{6}\int_{-\infty}^{\infty}S(f)\,\FRB(f)\,df,
\label{eq:r}
\end{equation}
where $\FRB(f)=\lim_{m\to\infty}\mathbb E_{\rm seq}[|\bm{Y}_{\rm seq}(f)|^2]/m$ is the intrinsic RB filter function of a given compilation. Evaluating this limit for unequal-duration random Clifford sequences yields the closed-form expression
\begin{align}
\FRB(f)&=\Ec\!\left[|\bm{Y}_c(f)|^2\right] \nonumber\\
&\quad +2\,\RePart\!\left[\bm{u}(f)\bigl(I-\Lambda(f)^\dagger\bigr)^{-1}\overline{\bm{Y}}(f)^\dagger\right],
\label{eq:closed}
\end{align}
where $\Ec[\cdot]$ denotes the uniform average over the 24 compiled Clifford gates, with $Z_c(f)=e^{-i2\pi fT_c}G_c$, $\overline{\bm{Y}}(f)=\Ec[\bm{Y}_c(f)]$, $\Lambda(f)=\Ec[Z_c(f)]$, and $\bm{u}(f)=\Ec[\bm{Y}_c(f)Z_c(f)^\dagger]$. The first term gives the mean squared response of an individual Clifford gate, while the second captures cross-Clifford correlations. When all 24 Clifford gates have equal duration $T$, the common phase factor $e^{-i2\pi fT}$ factors out, $\Lambda(f)=e^{-i2\pi fT}\Ec[G_c]=0$, and consequently only adjacent Clifford pairs contribute to the cross term~\cite{Brillant2025}. By contrast, when the compiled Cliffords have unequal durations, $\Lambda(f)$ can be nonzero at $f\neq 0$, so $(I-\Lambda(f)^\dagger)^{-1}$ resums correlations across all Clifford separations.

\begin{figure}[t]
\includegraphics{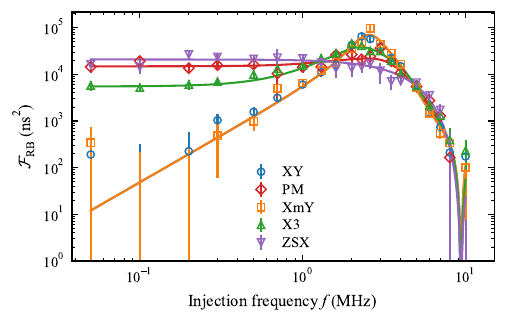}
\caption{RB filter function measured via single-frequency ($f$) detuning noise injection [Eq.~\eqref{eq:dr}] for five compilations. Solid curves show parameter-free predictions from Eq.~\eqref{eq:closed} for 80-ns square pulses (the XY and XmY curves coincide). Six of the 100 estimates are negative (consistent with zero within 68\% confidence intervals) and omitted on the logarithmic scale; error bars show positive portions of the 68\% paired bootstrap intervals within the plotted range.}
\label{fig:ff}
\end{figure}

We compare five different single-qubit Clifford compilations---denoted XY, XmY, X3, PM, and ZSX in Fig.~\ref{fig:1}(a)---built from calibrated $\pi/2$ pulses sharing a common amplitude and envelope: changing only the drive phase implements $\pi/2$ rotations about $\pm x$ and $\pm y$ ($X_{\pm\pi/2}$ and $Y_{\pm\pi/2}$), supplemented by zero-duration virtual-$Z$ gates that update subsequent pulse phases~\cite{McKay2017}. Specifically, XY uses $X_{\pi/2}$ and $Y_{\pi/2}$ ($\bar{n}=3.08$ physical $\pi/2$ pulses per Clifford), and XmY uses $X_{\pi/2}$ and $Y_{-\pi/2}$ ($\bar{n}=3.08$). By comparison, X3 adds $X_{-\pi/2}$ to XY ($\bar{n}=2.58$), PM uses all four $X_{\pm\pi/2}$ and $Y_{\pm\pi/2}$ pulses ($\bar{n}=2.17$), and ZSX combines two $X_{\pi/2}$ pulses with virtual-$Z$ gates (equal duration for all 24 Clifford gates, $\bar{n}=2.00$), a decomposition widely used in superconducting-qubit RB~\cite{McKay2017,Brillant2025}; the full compilation tables are given in Sec.~S1~C of the Supplemental Material. For weak, temporally uncorrelated stochastic errors of equal strength per physical pulse, the leading error per Clifford $r$ would scale linearly with $\bar{n}$~\cite{McKay2017,Boone2019}, keeping $r/\bar{n}$ constant across all five compilations. However, correlated detuning noise breaks this scaling. For 80-ns square pulses, Eq.~\eqref{eq:closed} yields the solid theoretical curves in Fig.~\ref{fig:ff}: the five compilations separate into four distinct frequency responses, with XY and XmY sharing an identical $\FRB(f)$ that vanishes as $f\to 0$ despite having the largest $\bar{n}$.

The physical origin of compilation-dependent filtering is most transparent in the static limit ($f\to 0$), where a constant detuning $\delta$ gives the leading-order error per Clifford $r=(2\pi)^2\delta^2\FRB(0)/6$, as follows from Eq.~\eqref{eq:r}. In the rotating frame, a small static detuning $\delta$ tilts the rotation axis of each physical $\pi/2$ pulse out of the $xy$ plane to first order in $\delta$, yielding an $O(\delta^2)$ infidelity for an isolated pulse. In a sequence, however, these first-order axis tilts can all be represented by a single common reference-frame rotation if and only if the native pulses use at most two non-opposite physical drive axes (Sec.~S2~D of the Supplemental Material). This reference-frame rotation cancels at every internal pulse boundary and survives only at the sequence ends, where it is absorbed into SPAM rather than the RB decay rate~\cite{Proctor2017,Wallman2018,CarignanDugas2018,Polloreno2026}. We call such a compilation \emph{protected}: for XY and XmY, the first-order rotation error cancels ($\FRB(0)=0$), leaving only second-order errors in the rotation angle and interaxis angle, and thus an $O(\delta^4)$ residual static RB infidelity. By contrast, X3 uses three physical drive axes, while PM and ZSX use all four (in ZSX, virtual-$Z$ gates switch the physical drive axis of subsequent $X_{\pi/2}$ pulses among $\pm x$ and $\pm y$). Without a common frame, these three compilations retain distinct nonzero values of $\FRB(0)$ and thus $O(\delta^2)$ static RB infidelities (Sec.~S2~D and Table~S2 of the Supplemental Material). A related contrast between two- and four-axis compilations was recently reported in RB simulations of BIR-4 pulses~\cite{Pushp2026}. At $f=0$, the cross-Clifford term in Eq.~\eqref{eq:closed} suppresses the single-Clifford contribution completely for XY and XmY and partially for X3, leaves it nearly unchanged for PM, and amplifies it for ZSX (Table~S2 of the Supplemental Material). Moreover, because $\FRB(f)$ varies smoothly with frequency and vanishes at $f=0$ for XY and XmY, this protection extends from static detuning to low-frequency fluctuations.

\textit{Filter-function measurement in a silicon spin qubit.}---To measure $\FRB(f)$ directly across frequencies using standard RB, we inject a sinusoidal detuning,
\begin{equation}
\delta_{\rm inj}(t)=a\cos(2\pi ft+\varphi_0),
\label{eq:inj}
\end{equation}
with modulation amplitude $a$, frequency $f$, and random initial phase $\varphi_0$. Experimentally, we implement Eq.~\eqref{eq:inj} by adding a continuous drive-phase modulation $\Delta\phi(t)=-2\pi\int_0^t\delta_{\rm inj}(t')\,dt'$ across each sequence (with $t=0$ at the start of the circuit), equivalent up to an unobservable final $Z$ rotation in population readout. Drawing $\varphi_0$ uniformly from $[0,2\pi)$ for each random sequence and length yields a stationary process with two-sided power spectral density $S_{\rm inj}(f')=(a^2/4)[\delta_{\rm D}(f'-f)+\delta_{\rm D}(f'+f)]$, where $\delta_{\rm D}$ is the Dirac delta function. Substituting $S_{\rm inj}(f')$ into Eq.~\eqref{eq:r} yields the leading-order excess error per Clifford
\begin{equation}
\Delta r\equiv r_{\rm inj}-r_{\rm ref}=\frac{(2\pi)^2}{6}\,\frac{a^2}{2}\,\FRB(f),
\label{eq:dr}
\end{equation}
which we measure via paired RB traces acquired consecutively with and without injection (Sec.~S1~B of the Supplemental Material).

We demonstrate this protocol on a single-electron spin qubit (Q1) in a Si/SiGe quantum dot [Fig.~\ref{fig:1}(b)], driven by electric-dipole spin resonance in a micromagnet gradient, with initialization and readout via Pauli spin blockade with the neighboring qubit Q2. Physical $\pi/2$ pulses are 80-ns square microwave pulses ($t_g=80$~ns) applied back to back. Figure~\ref{fig:1}(c) shows the measured coherence decays, yielding $T_2^*=1.11\,\mu\mathrm{s}$ (Ramsey) and $T_{2,\mathrm{echo}}=68.9\,\mu\mathrm{s}$ (Hahn echo), while CPMG with $N=64$ refocusing pulses extends the coherence time to $687\,\mu\mathrm{s}$. This substantial enhancement in coherence under refocusing indicates that free-evolution coherence is limited primarily by slow qubit-frequency fluctuations, probably originating from charge noise mediated by the micromagnet field gradient~\cite{Yoneda2018,Struck2020} and from nuclear-spin fluctuations~\cite{RojasArias2025}.

For each of the five compilations, we use 30 random Clifford sequences at each length $m=1,2,4,\dots,1024$, with two recovery Clifford gates mapping the ideal final state to $|0\rangle$ and $|1\rangle$, respectively. Fitting the difference between the two measured probabilities to $D(m)=Ap^m$ reduces the effects of readout offset~\cite{Fogarty2015} and slow readout drift, yielding $r=(1-p)/2$ with 68\% confidence intervals obtained via bootstrap resampling (Sec.~S1~B of the Supplemental Material). For each random Clifford sequence and recovery gate, all five compiled circuits are executed sequentially within a single waveform repeated 1000 times [Fig.~\ref{fig:1}(a)], so that they share the same calibration and experience nearly identical noise environments.

Figure~\ref{fig:ff} shows that, across 20 noise-injection frequencies from 0.05 to 10~MHz and all five compilations, the measured $\FRB(f)$ agrees quantitatively with the parameter-free predictions of Eq.~\eqref{eq:closed} (Sec.~S2~C of the Supplemental Material). At low frequencies ($f < 0.5$~MHz), the filter functions of the unprotected compilations X3, PM, and ZSX approach their distinct nonzero plateaus $\FRB(0)$, whereas those for the protected compilations XY and XmY lie far below these plateaus. This low-frequency protection comes with a spectral trade-off. As shown in Sec.~S2~E of the Supplemental Material, the filter function obeys the sum rule $\int_{-\infty}^{\infty}\FRB(f)\,df=\bar{n}t_g$, so, at fixed $\bar{n}$, suppressing low-frequency susceptibility shifts filter weight to higher frequencies. Combining the largest total area ($\bar{n}=3.08$) with $\FRB(0)=0$, XY and XmY exhibit a pronounced peak in $\FRB(f)$ near 2.6~MHz, where the measured values for both XY and XmY exceed those of all three unprotected compilations, showing that no single compilation is universally superior across frequencies. Above $\sim 4$~MHz, all five curves show a similar roll-off as faster detuning oscillations increasingly average out within each pulse. Below 1~MHz, a few measured points for XY and XmY scatter around the leading-order prediction, where statistical uncertainty and higher-order detuning contributions become significant (Sec.~S3 of the Supplemental Material).

\begin{figure}[t]
\includegraphics{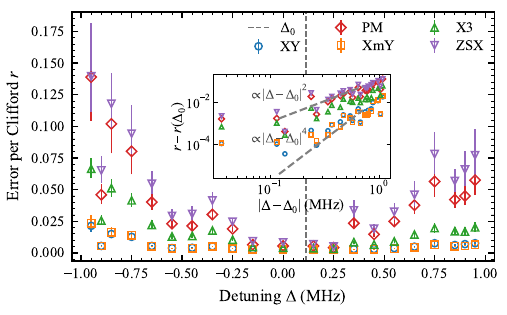}
\caption{RB error per Clifford versus static detuning offset $\Delta$ for five Clifford compilations built from the same $\pi/2$ pulse, fitted by $r(\Delta_0)+a_2(\Delta-\Delta_0)^2+a_4(\Delta-\Delta_0)^4$ to extract a common center $\Delta_0$ (vertical dashed line) and a separate baseline $r(\Delta_0)$ for each compilation. Inset: positive $r-r(\Delta_0)$ versus $|\Delta-\Delta_0|$ with quadratic and quartic reference lines. Error bars are 68\% bootstrap confidence intervals.}
\label{fig:static}
\end{figure}

\textit{Impact on standard and interleaved RB.}---This spectral filtering also produces large compilation-dependent differences in the error rates extracted from standard RB and IRB both under applied static offsets and under the qubit's intrinsic low-frequency noise. We first apply a static detuning offset $\Delta=f_d-f_{\rm cal}$ relative to the calibrated frequency in standard RB to directly probe the $f\to 0$ limit, as shown in Fig.~\ref{fig:static}. Symmetric about a common center $\Delta_0\approx +0.1$~MHz (dashed line in Fig.~\ref{fig:static}), the error rates extracted from XY and XmY vary slowly across the measured offset range, whereas those from X3, PM, and ZSX rise rapidly on both sides. At large offsets ($|\Delta-\Delta_0| > 0.3$~MHz), the error per Clifford for ZSX is 6 to 12 times that for XY despite XY using $\sim 1.5$ times as many physical pulses, opposite to the $r\propto\bar{n}$ scaling expected for uncorrelated errors~\cite{McKay2017}. In the logarithmic inset of Fig.~\ref{fig:static}, $r-r(\Delta_0)$ rises quadratically (parallel to the $\propto|\Delta-\Delta_0|^2$ dashed guide) for the unprotected compilations X3, PM, and ZSX, whereas for the protected compilations XY and XmY it lies well below these data, consistent with the predicted cancellation of first-order static rotation errors. Slow qubit-frequency drift manifests in Fig.~\ref{fig:static} as synchronous point-to-point fluctuations across all five curves because the five compilations are executed sequentially within a single waveform. At small offsets ($|\Delta-\Delta_0| < 0.2$~MHz), averaging the quartic error-rate response of XY and XmY over intrinsic low-frequency fluctuations introduces a small quadratic term. This quadratic contribution, slow frequency drift, and fitting uncertainties in $r$ prevent the ideal quartic scaling from being resolved in experiment. Notably, the offset $\Delta_0$ of the symmetry center from the calibrated frequency may partly arise from a drive-induced frequency shift during continuous microwave driving in RB~\cite{Takeda2018,Undseth2023,Wu2026}.

Because common-frame protection extends from static detuning to intrinsic low-frequency fluctuations, compilation-dependent error-rate differences remain large even near the symmetry center at $\Delta=+0.15$~MHz (the sampled point closest to $\Delta_0$), where the net static detuning is nearly canceled. At this point, $r\approx 2.7\times 10^{-3}$ for XY and XmY, rising to $r\approx 3.7\times 10^{-3}$ for X3, $5.4\times 10^{-3}$ for PM, and $6.9\times 10^{-3}$ for ZSX, in agreement with the scale and ordering expected from $\FRB(0)$ and $T_2^*$ (Sec.~S4~A and Table~S3 of the Supplemental Material). Compared with XY, ZSX exhibits a $\sim 2.5$-fold larger error per Clifford $r$, and a nearly fourfold larger pulse-normalized error $r/\bar{n}$.

Common-frame protection has an equivalent effect in IRB~\cite{Magesan2012IRB}, which inserts a target gate $G$ after every random Clifford gate to estimate its gate error $r_G$ under uncorrelated noise. Under low-frequency detuning noise, however, an inserted gate compatible with a protected reference's common frame introduces little additional detuning error, whereas an incompatible gate breaks the common-frame protection and yields a much larger $r_G$, even for a zero-duration virtual-$Z$ gate.

We perform IRB at $\Delta=0$ using all five compilations as references, acquiring the reference and interleaved RB traces consecutively for each sequence (Sec.~S1~B of the Supplemental Material). Figure~\ref{fig:irb} compares the IRB decays for two reference compilations, XY and ZSX, with either an inserted physical $X_{\pi/2}$ pulse (preserving XY's common-frame protection) or an inserted zero-duration virtual-$Z_{\pi/2}$ gate (which shifts subsequent drive phases and breaks that protection). Under the protected XY reference [Fig.~\ref{fig:irb}, top], physical $X_{\pi/2}$ yields $r_X=3.82\times 10^{-4}$, whereas virtual-$Z_{\pi/2}$ accelerates the decay, yielding $r_Z=1.61\times 10^{-3}$. In contrast, for the unprotected ZSX reference [Fig.~\ref{fig:irb}, bottom], the ordering of $r_X$ and $r_Z$ reverses: virtual-$Z_{\pi/2}$ tracks the reference closely ($r_Z=-3.5\times 10^{-4}$, consistent with zero within statistical uncertainty), whereas physical $X_{\pi/2}$ yields $r_X=3.93\times 10^{-3}$, an order of magnitude larger than under the XY reference. This strong dependence on the reference compilation observed for both physical $X_{\pi/2}$ and zero-duration virtual-$Z_{\pi/2}$ gates shows that, under low-frequency detuning noise, IRB captures not only isolated gate fidelity, but also how the inserted gate modifies cross-gate error accumulation in the reference compilation. Results for the remaining three references at $\Delta=0$, full detuning scans across all five references, and a static-limit IRB analysis are given in Sec.~S4~B of the Supplemental Material.

\begin{figure}[t]
\includegraphics{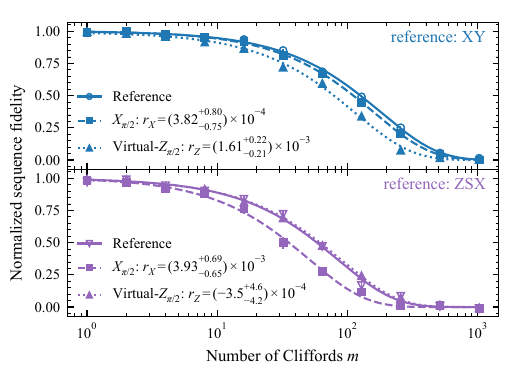}
\caption{Interleaved RB decays at $\Delta=0$ for XY (top) and ZSX (bottom) references, comparing the reference with sequences interleaving a physical $X_{\pi/2}$ pulse or a virtual-$Z_{\pi/2}$ gate. Data and $Ap^m$ fits are normalized to the fitted reference amplitude $A_{\rm ref}$, showing the normalized sequence fidelity $D(m)/A_{\rm ref}$; error bars are standard errors of the mean over 30 random sequences, and legends give $r_X$ and $r_Z$ with 68\% paired bootstrap intervals.}
\label{fig:irb}
\end{figure}

\textit{Discussion.}---Protected compilation provides a circuit-level layer for suppressing low-frequency detuning errors, complementing idle refocusing (echo and CPMG) and intragate pulse shaping or dynamically corrected gates. For XY and XmY, it achieves this low-frequency suppression without pulse shaping or extra decoupling pulses, at a cost of only $\sim 1.5$ times the mean driven time of ZSX per Clifford. This common-frame cancellation is not restricted to square pulses: it holds for any shared single-phase $\pi/2$ pulse shape, extends to arbitrary-angle rotations about the same two non-opposite drive axes for fixed-amplitude square pulses, and can be tested for arbitrary-angle shaped pulses as described in Sec.~S2~D of the Supplemental Material. Moreover, this protection suppresses first-order static error accumulation across any single-qubit circuit built from the protected native gates, as long as no frame-breaking operations (extra drive axes, virtual-$Z$ gates, or finite-duration idle intervals) are introduced. However, it targets only low-frequency detuning noise, providing no general advantage at higher frequencies and no protection against pulse-amplitude errors (Sec.~S2~D of the Supplemental Material). Extending this protection to multi-qubit circuits with two-qubit gates remains an open question.

These findings also clarify how to interpret RB and IRB under temporally correlated detuning noise. Standard RB measures error accumulation in compiled sequences rather than the error of an isolated gate, while IRB reflects both the inserted gate's own error and how it preserves or disrupts that accumulation. Single-qubit RB and IRB error rates therefore characterize a specific compilation and cannot be compared without specifying it. Finally, our closed-form RB filter function [Eq.~\eqref{eq:closed}], drive-phase criterion, and phase-modulation protocol apply broadly to qubits with controllable drive phases subject to detuning noise. Native-gate compilation thus acts as a quantitatively predictable spectral filter for any weak stationary detuning-noise spectrum, allowing compilations to be chosen to match a qubit's noise environment.

\begin{acknowledgments}
This work was supported by the Quantum Science and Technology-National Science and Technology Major Project (Grant No. 2021ZD0302300), the National Natural Science Foundation of China (Grant Nos. 12474490 and 12574552) and the Anhui Provincial Natural Science Foundation (Grant No. 2508085ZD001). Part of this work was carried out at the University of Science and Technology of China Center for Micro- and Nanoscale Research and Fabrication.

\end{acknowledgments}

\textit{Data availability.}---The data supporting this study are available from the corresponding author upon reasonable request.

\bibliography{refs}

\end{document}